\documentclass[reprint,superscriptaddress,aps,prb]{revtex4-2}

\usepackage{amssymb}
\usepackage{amsmath}
\usepackage{graphicx}
\usepackage{xcolor}
\usepackage[colorlinks=true, linkcolor=blue, citecolor=blue, urlcolor=blue]{hyperref}
\usepackage{bbold}
\usepackage{mathtools}
\usepackage{comment}
\usepackage[bbgreekl]{mathbbol}
\DeclareSymbolFontAlphabet{\amsmathbb}{AMSb}
\usepackage{dsfont}
\usepackage{cellspace}
\usepackage{scalerel}
\usepackage{bm}

\newcommand{\dMBR}{\mathcal{M}^\rho}
\usepackage[colorlinks=true, linkcolor=blue, citecolor=blue, urlcolor=blue]{hyperref}

\begin{document}

\title{Exchange-symmetry obstructs detection of time-reversal breaking from density\\-- why a bad measurement apparatus can be advantageous --}
\author{Laila Henkes}
\affiliation{Institute for Theoretical Physics, Georg-August-Universit\"{a}t G\"{o}ttingen, 37077 G\"{o}ttingen, Germany}
\author{Matthias Krüger}
\affiliation{Institute for Theoretical Physics, Georg-August-Universit\"{a}t G\"{o}ttingen, 37077 G\"{o}ttingen, Germany}

\begin{abstract}
    Detecting broken time-reversal symmetry from particle trajectories is commonly assumed to be easier if particles are observed with higher precision. We show that this is not always true, as exemplified for the non-equilibrium model of two harmonically coupled Brownian particles at different temperatures: We find that intermittent observation of one particle  can enhance the signal  of broken time-reversal symmetry, rather than decreasing it. We explain this counter intuitive finding through an exchange-symmetry blindness: 
    We show that under certain conditions for interactions and particle dynamics, time reversal is equivalent to swapping particle labels, making any exchange-symmetric observable blind to broken time-reversal symmetry. Intermittent observation breaks this exchange symmetry and restores detectability, with optimal detection at an intermediate observation probability.
\end{abstract}

\maketitle


\section{Introduction}
Detecting whether a physical system violates time-reversal symmetry and thereby operates out of thermodynamic equilibrium is a central problem in statistical physics \cite{Seifert_review_inference,Dieball_time_reversal} with applications ranging from active matter \cite{OByrne_avtive_matter_review,fodor_active_matter} to biological systems \cite{Glassman_bio,Ritort_biophysics}. A wide variety of methods have been proposed to detect broken time-reversal symmetry from trajectory data, e.g., by identifying currents \cite{Gnesotto_review,Battle_currents,Frishman_entropy}, from which entropy bounds can be derived, such as the thermodynamic uncertainty relation \cite{Seifert_TUR,Dieball_TUR,Horowitz_TUR}. Another approach is to investigate multi-point correlators at two or more time points \cite{Gladrow_correlator,Ohag_correlator,Kento_correlator,Muenker_MBR,Knotz_MBR_posdens}. Time-antisymmetric parts of such correlators can also be used to find entropy bounds \cite{Yoshihiko_ftur,Knotz_entropy}. A common finding is that more complete observation of the system leads to better detection \cite{Dieball_time_reversal,Esposito_coarse_graining,Kawaguchi_hidden_entropy}: tracking more particles, with higher time resolution, should in principle provide more information about the underlying irreversibility.

In this paper we show that this intuition is fundamentally incomplete. Consider two overdamped particles with equal diffusion  coefficient in arbitrary spatial dimension, coupled by a harmonic spring, each in contact with an independent thermal bath at a different temperature. Time reversal of this system is statistically indistinguishable from simply swapping the particle labels. As a consequence, any observable that is symmetric under particle exchange, in particular the standard particle density, cannot detect broken time-reversal symmetry, regardless of the detection method or the length of the trajectory. This is not a failure of statistical power; it is a structural obstruction rooted in a symmetry of the dynamics itself.

This obstruction can be lifted by asymmetric weighting of the particles, or,  counter intuitively, by reducing observation quality. Tracking one particle only intermittently breaks the exchange symmetry of the observable and restores detectability. We show that, consequently, the optimal detection is achieved not at highest observation quality, but at an intermediate weight or observation probability. This suggests that intermittent loss of particle trajectories in tracking experiments, typically regarded as a source of error, can in fact enhance the detection of non-equilibrium activity.

The paper is structured as follows. In Sec.~\ref{sec:example}, we study the example system of two harmonically coupled particles at different temperature. Studying the density of this system, we demonstrate that two different time-reversal markers have increased detection at lower observation frequency of one of the particles. The underlying reason for this, a combination of exchange symmetry of the density and time reversal, is discussed in Sec.~\ref{sec:symmetries}. In that section, we also generalise our finding to two-particle systems in arbitrary dimension and analyse the conditions on the interaction-potential for the exchange-symmetry blindness to occur. Different ways of breaking the exchange symmetry of the density and thereby increasing its time-reversal asymmetry are shown in Sec.~\ref{sec:other_ways}.  We discuss our results in Sec.~\ref{sec:discussion}.

\section{Example system: Harmonically coupled particles at different temperatures}
\label{sec:example}
\subsection{Model}
Consider two particles at positions $x_1$ and $x_2$ in one dimension, connected by a harmonic spring with spring constant $k$. 
Each particle is coupled to an independent thermal bath with temperature $T_i$ and friction $\gamma_i$, such that the diffusion constant of particle $i$ is $D_i=k_\mathrm{B}T_i/\gamma_i$, where $k_\mathrm{B}$ is the Boltzmann constant. 
The system is described by the Langevin equations
\begin{subequations}
\label{eqs:langevin_2harmpt}
    \begin{align}
    \label{eq:2hcpt_1}
        \Dot{x}_1&=-\frac{k}{\gamma_1}(x_1-x_2)+\sqrt{2D_1}\eta_1,\\
    \label{eq:2hcpt_2}
        \Dot{x}_2&=-\frac{k}{\gamma_2}(x_2-x_1)+\sqrt{2D_2}\eta_2.
    \end{align}
\end{subequations}
Here, $\eta_1$ and $\eta_2$ are independent Gaussian white noises with correlations $\langle \eta_i(t)\eta_j(t')\rangle=\delta_{i,j}\delta(t-t')$. The system is out of equilibrium whenever $T_1 \neq T_2$, i.e., when $D_1/\gamma_1 \neq D_2/\gamma_2$. Our goal is to detect broken time-reversal symmetry from the trajectory data of the two particles, without knowledge of the microscopic forces acting on the particles - as is typically the case of experiments, where only positions are accessible. Since each particle individually is a one-dimensional Gaussian process, which is time-reversal symmetric \cite{Weiss_1d_Gaussian,Netz_1d_Gaussian,gardiner_stochastic_methods}, only observables depending on both particles are able to detect broken time-reversal symmetry.

\subsection{Indistinguishability and the microscopic density}
Assume further that the particles are indistinguishable, which is a typical experimental reality: At every (measurement) time step, we obtain two particle coordinates,  but no information which coordinate belongs to which particle. Because the particles are indistinguishable, it is natural to use an observable in which the particle positions enter in an exchange symmetric way. One natural choice, which we will follow, is the Fourier transform of microscopic density, which, for the two particles in one dimension reads,
\begin{equation}
\label{eq:density_ft}
    \rho_q(t)=\frac{1}{2}\sum_{j=1}^2 e^{i q x_j(t)}.
\end{equation}
$\rho_q$ is obviously symmetric under exchange of particle indices.  
We will show in Sec.~\ref{sec:symmetries} that the main findings of this manuscript are not specific to choosing $\rho_q$, but they apply to any exchange-symmetric observable. 
\subsection{Detection Method 1: Mean Back Relaxation}
One method to detect broken time-reversal symmetry is mean back relaxation (MBR) \cite{Muenker_MBR,Knotz_tau,Knotz_cells}. As has been pointed out \cite{Knotz_MBR_posdens}, MBR for the density of Eq.~\eqref{eq:density_ft}, (sometimes denoted density MBD, or dMBR) may be used for that purpose in the current situation of two particles without confining potential. 
dMBR is defined as the ratio of density changes in two different time intervals, namely 
$[-\tau,0]$ and $[0,t]$,  \cite{Knotz_MBR_posdens}
\begin{equation}
    \label{eq:dMBR_def}
    \dMBR(\tau,t,l,q) = \left\langle -\frac{\rho_{q}(t)-\rho_{q}(0)}{\rho_{q}(0)-\rho_{q}(-\tau)} \vartheta_l(|\rho_{q}(0)-\rho_{q}(-\tau)|) \right\rangle,
\end{equation}
where $\vartheta_l(x) = \theta(x-l)/\langle \theta(x-l)\rangle$ with Heaviside step-function $\theta$ avoids division by $0$. dMBR thus depends on $\tau$ and $t$, and also on the wavenumber $q$ and the cut off value $l$. It can be shown that, if the stochastic process $\rho_q(t)$ is time reversal symmetric, $\lim_{t\to\infty}\dMBR(\tau,t,l,q)= 1/2$ \cite{Knotz_MBR_posdens}. Therefore, any deviation of the long-time limit of dMBR from $1/2$ indicates that time-reversal symmetry is broken.

\begin{figure}[ht]
    \centering
    \includegraphics[width=0.75\linewidth]{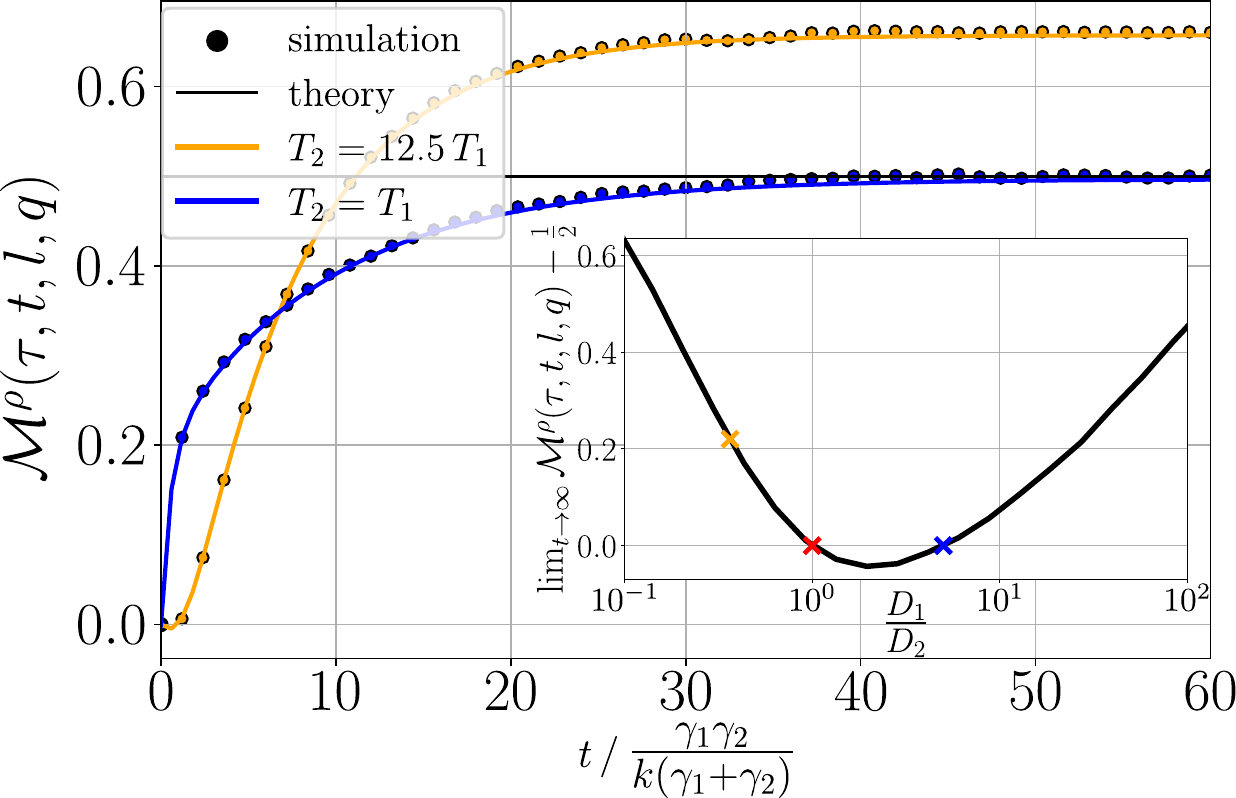}
    \caption{Density MBR as a function of time obtained from Eq.~\eqref{eq:dMBR_2hcpt_w} and from simulations, showing the case of equal temperatures (blue) and different temperatures (yellow, $T_2=12.5\,T_1$). Here, $\gamma_2/\gamma_1=5,q=\sqrt{3k/(2k_\mathrm{B}(T_1+T_2))}, \tau=\gamma_1/k$, and $l\rightarrow0$. The inset shows the long-time limit of dMBR obtained from Eq.~\eqref{eq:dMBR_2hcpt_w_longtime} as a function of $D_1/D_2$. The blue and yellow crosses mark the values of $D_1/D_2$ used in the main graph.}
    \label{fig:dMBR_t}
\end{figure}

For the given example model of Eqs.~\eqref{eqs:langevin_2harmpt}, dMBR can be found analytically in the limit $l\rightarrow 0$, see App.~\ref{ap:dMBR_w}. Although generally complex, dMBR for this system is real for real wavenumbers $q$, as can be seen from Eq.~\eqref{eq:dMBR_2hcpt_w}.  Figure ~\ref{fig:dMBR_t} shows   dMBR as a function of time, comparing the analytical results to simulation, for parameters with equal temperatures, and different ones. We choose $\tau = \gamma_1/k$, the relaxation time of particle $1$, and $q = \sqrt{3k/(2k_\mathrm{B}(T_1+T_2))}$. As can be seen from Eq.~\eqref{eq:dMBR_2hcpt_w}, convergence of dMBR to its long-time limit slows for small $q$; the chosen value ensures convergence within reasonable computation time. The qualitative behaviour is similar for a wide range of parameters, although dMBR depends on them. For the case of equilibrium ($T_1=T_2$, blue line), dMBR converges to $1/2$, while, for $T_1\not=T_2$ (yellow curve), the long-time limit deviates from $1/2$. The magnitude of this deviation depends on the system parameters. In the inset of Fig.~\ref{fig:dMBR_t}, the dependence of the long-time limit on $D_1/D_2$ is shown. Interestingly, $\mathcal{M}^\rho - 1/2$ has two zeros: the expected one at $T_1 = T_2$ (equilibrium), marked by the blue cross in Fig. 1, and an additional one at $D_1 = D_2$, marked by the red cross. At the latter, $T_1 \neq T_2$ for the chosen parameters, so the system is out of equilibrium, yet dMBR fails to detect broken time-reversal symmetry.

\begin{figure}[ht]
    \centering
    \includegraphics[width=0.75\linewidth]{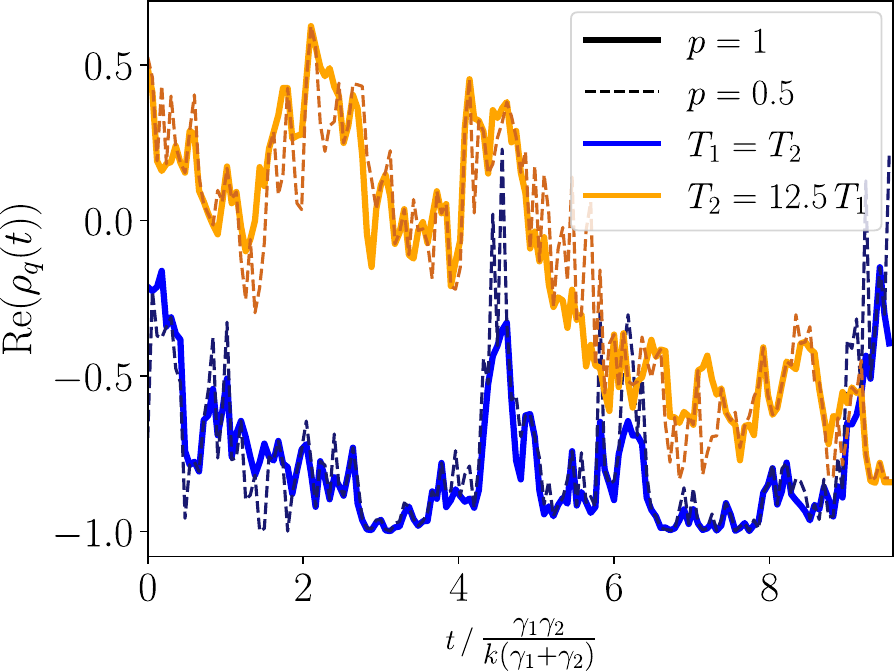}
    \caption{Example trajectory of $\mathrm{Re}(\rho_q)$ for full observation ($p=1$) and partial observation ($p=0.5$). The parameters are the same as in Fig.~\ref{fig:dMBR_t}, i.e., blue marks equilibrium and yellow the case of different temperatures.}
    \label{fig:rho_example_trajectory}
\end{figure}

We now introduce a reduced observation probability $p < 1$ for particle $2$ at any time step. Whenever particle $2$ is not observed, the sum in Eq~\eqref{eq:density_ft} runs only over particle $1$ (and division by $2$ is omitted).  In other words, we mimic a device that does not reliably track the position of particle $2$. Example trajectories of $\mathrm{Re}(\rho_q)$ for $p=1$ and $p=0.5$ are shown in Fig.~\ref{fig:rho_example_trajectory}. 

\begin{figure}[ht]
    \centering
    \includegraphics[width=0.75\linewidth]{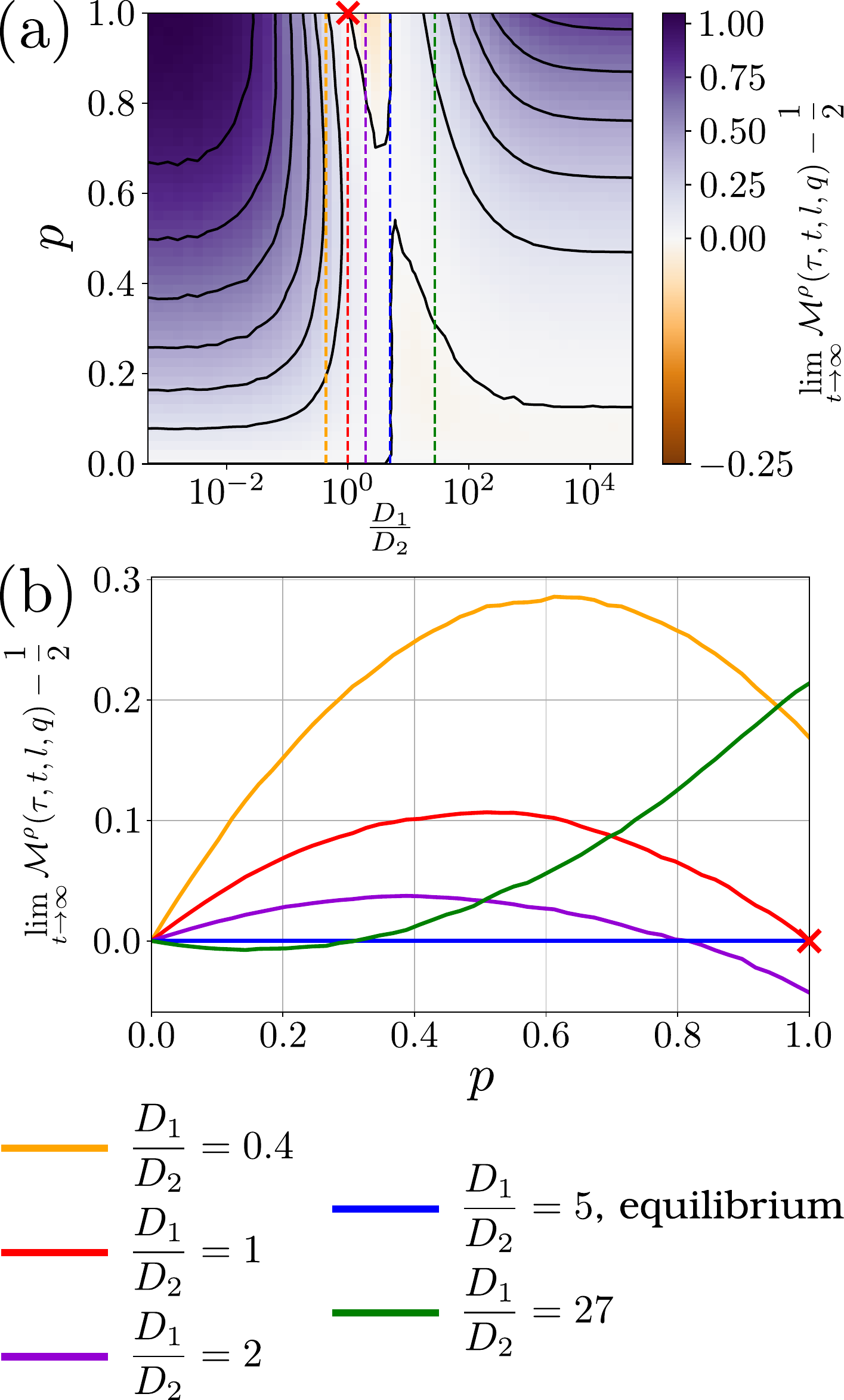}
    \caption{(a) Deviation of long-time dMBR~\eqref{eq:dMBR_2hcpt_p_longtime} from $1/2$ as a function of probability $p$ of seeing particle $2$ and the ratio $D_1/D_2$. Here, $\gamma_2/\gamma_1=5,q=\sqrt{3k/(2k_\mathrm{B}(T_1+T_2))}, \tau=\gamma_1/k$, and $l\rightarrow0$. The dashed blue vertical line marks the case of $T_1=T_2$ where the system is time-reversal symmetric. The red cross marks the blind spot $D_1=D_2$, $p=1$. In (b), the deviation from $1/2$ is shown at fixed $D_1/D_2$ indicated by the coloured dashed lines in (a).}
    \label{fig:p_dMBR}
\end{figure}

The results of dMBR for different $D_1/D_2$ and $p$ are shown in Fig.~\ref{fig:p_dMBR}. Surprisingly, for $D_1 = D_2$, dMBR \emph{does} deviate from $1/2$ for any $p < 1$: reducing the observation quality of particle $2$ reveals the broken time-reversal symmetry which full observation misses. The deviation from $1/2$ becomes strongest for $p = 1/2$ (red curve in Fig.~\ref{fig:p_dMBR}(b)).

While reducing $p$ lifts the blind spot at $D_1 = D_2$, it can also improve detection for $D_1 \neq D_2$, where the symmetric density already detects broken time-reversal symmetry. The curves in Fig.~\ref{fig:p_dMBR}(b) are non-monotonic in $p$, with local or global extrema at $p < 1$. The local extrema can be determined analytically in principle, as shown in App.~\ref{ap:dMBR_p}: the long-time limit of dMBR is a second-order polynomial in $p$, whose extremum can be expressed in closed form. The structural reason for the blind spot at $D_1=D_2$ and why decreasing $p$ helps is discussed in Sec.~\ref{sec:symmetries}.

To ensure that this effect is not an artifact of dMBR as a detection method, we consider a second independent approach in the following subsection.

\subsection{Detection method 2: Distribution  of time of maximum}
To ensure that this effect is not some artifact of dMBR as a detection method for broken time-reversal symmetry, we consider also a second method \cite{Mori_tm}. This method uses the distribution of the time to reach a maximum of a trajectory.
For a stationary one-dimensional trajectory, consider a fixed time window of length $\mathcal{T}$ and let $t_m$ denote the time within the time interval $[0, \mathcal{T}]$ at which the trajectory reaches its maximum. For time-reversal symmetric processes, the distribution of $t_m$ is symmetric around $\mathcal{T}/2$ \cite{Mori_tm,Mori_tm_examples}, so any asymmetry of this distribution and in particular any deviation of $\langle t_m\rangle/\mathcal{T}$ from $1/2$ indicates broken time-reversal symmetry. To obtain a real scalar observable from a multi-particle system, we take the real part of the Fourier-transformed density $\rho_q$ defined in Eq.~\eqref{eq:density_ft}.

\begin{figure}[ht]
    \centering
    \includegraphics[width=0.75\linewidth]{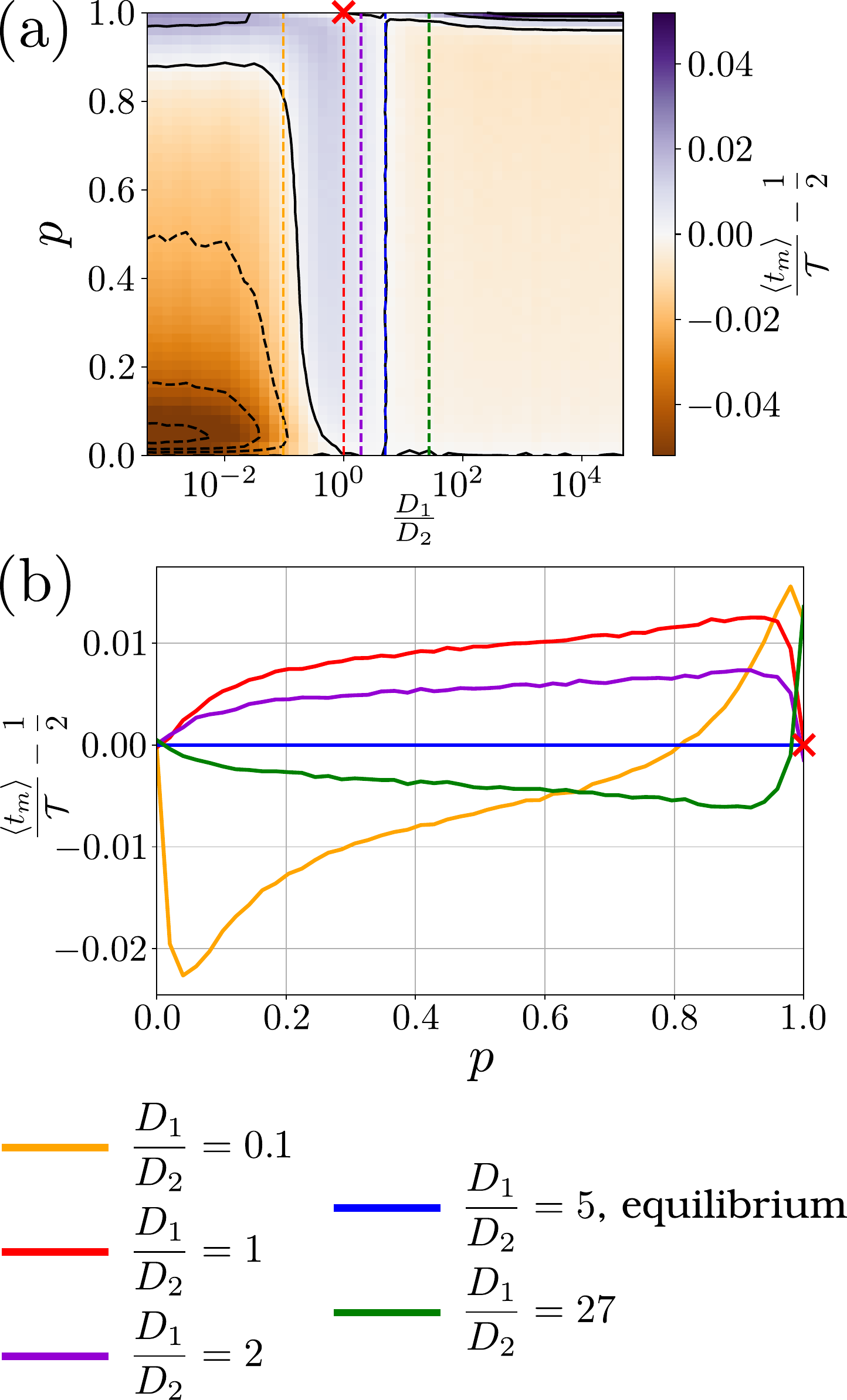}
    \caption{(a) Deviation of $\langle t_m\rangle/\mathcal{T}$ from $1/2$ as a function of probability $p$ of seeing particle $2$ and $D_1/D_2$. The system parameters are chosen as in Fig.~\ref{fig:p_dMBR}.  The dashed blue vertical line marks $T_1=T_2$,  where the system is time-reversal symmetric. The red cross marks the blind spot $D_1=D_2$, $p=1$. In (b), the deviation from $1/2$ is shown at fixed $D_1/D_2$ indicated by the coloured dashed lines in (a).}
    \label{fig:p_tm}
\end{figure}

The results for $\langle t_m\rangle/\mathcal{T}$ obtained from simulations of the example system of two harmonically coupled particles are shown in Fig.~\ref{fig:p_tm}. We find, also with this method, that broken time-reversal symmetry is detected in most cases, but not for $D_1=D_2$. As for dMBR, decreasing the  probability $p$ of observing particle $2$ makes it possible to detect broken time-reversal symmetry for $D_1=D_2$ and makes detection easier (increases the deviation of $\langle t_m\rangle/\mathcal{T}$ from $1/2$) for other combinations of $D_1/D_2$ around $1$. For $D_1/D_2 \lesssim 0.1$, the optimal observation probability is even below $10\%$. The curves differ in some details from the ones obtained by dMBR. But the surprising finding that intermitted observation of particle $2$ can increase the detectability of broken time-reversal symmetry is found with both methods. The structural reason for this blind spot and why decreasing $p$ helps, is discussed in Sec.~\ref{sec:symmetries}.

\section{Time reversal and exchange symmetry}
\label{sec:symmetries}
\subsection{For the example system of Eqs.~\eqref{eqs:langevin_2harmpt}}
To understand the blind spot at $D_1=D_2$ observed in Fig.~\ref{fig:dMBR_t}, we consider the time-reversed trajectories of the system introduced in Eqs.~\eqref{eqs:langevin_2harmpt}, which follow the corresponding dual Langevin equations. Their drift includes an additional term proportional to $\nabla\ln(P^s)$, where $P^s$ is the stationary probability distribution of the pair \cite{Anderson_time_reversal,Seifert_stochastic_thermodynamics}. The dual equations to Eqs.~\eqref{eqs:langevin_2harmpt}, for the time reversed trajectories $x_i^r(t)$, are
\begin{subequations}
\label{eqs:langevin_2harmpt_reverse}
    \begin{align}
    \label{eq:langevin_2pt_1}
        \Dot{x}_1^r&=\left[\frac{k}{\gamma_1}-\left(\frac{k}{\gamma_1}+\frac{k}{\gamma_2}\right)\frac{2D_1}{D_1+D_2}\right](x_1^r-x_2^r)+\sqrt{2D_1}\eta_1,\\    
        \label{eq:langevin_2pt_2}
        \Dot{x}_2^r&=\left[\frac{k}{\gamma_2}-\left(\frac{k}{\gamma_1}+\frac{k}{\gamma_2}\right)\frac{2D_2}{D_1+D_2}\right](x_2^r-x_1^r)+\sqrt{2D_2}\eta_2,
    \end{align}
\end{subequations}
with noise processes $\eta_i$ as in Eqs.~\eqref{eqs:langevin_2harmpt}.
For $T_1 = T_2$ (equilibrium), the dual dynamics are equal to the forward dynamics, as expected.
In this case $D_1\gamma_1 = D_2\gamma_2$, so that $2D_1/(D_1+D_2) = 2/\gamma_1\,1/(1/\gamma_1+1/\gamma_2)$, and the bracket in Eq.~\eqref{eq:langevin_2pt_1} reduces to $k/\gamma_1 - 2k/\gamma_1 = -k/\gamma_1$, which is the forward drift coefficient. The same holds for Eq.~\eqref{eq:langevin_2pt_2} with $1\leftrightarrow 2$.

Setting $D_1 = D_2 $ in Eqs.~\eqref{eqs:langevin_2harmpt_reverse}, we find that they become identical to Eqs.~\eqref{eqs:langevin_2harmpt}, however with particle indices swapped. In other words, if the particles are indistinguishable,  for $D_1 = D_2$,  the process of Eqs.~\eqref{eqs:langevin_2harmpt} is statistically identical to its time reversed process Eqs.~\eqref{eqs:langevin_2harmpt_reverse}, despite the two particles having different temperatures.   

This is precisely the reason why, for $D_1=D_2$, the density is insensitive to broken time-reversal symmetry: for $D_1=D_2$, time reversal acts as a particle exchange. Any observable symmetric under this exchange - including the Fourier-transformed density \eqref{eq:density_ft} - is insensitive to changing the direction of time. We call this the exchange-symmetry blindness.

To break this blindness, we have to break the exchange symmetry of the observable, i.e., the density in the  example in Sec.~\ref{sec:example}. This is precisely the case when the observation probability of particle 2 is $p<1$. In that case, the particles enter the density asymmetrically, hence breaking the exchange symmetry, and making it sensitive   time-reversal asymmetry, even for $D_1=D_2$. This is the finding of Figs.~\ref{fig:p_dMBR} and \ref{fig:p_tm}. For $D_1\not=D_2$ but close to it, using a $p<1$ can still improve the signal of time reversal breaking, as seen in the same figures. 

Two other ways to break the exchange symmetry are discussed in Sec.~\ref{sec:other_ways}. These are asymmetric weighting of the particles in the density and choosing different wavenumbers for the two particles. 

\subsection{General}
\label{sec:general_2pt}
The exchange-symmetry blindness is not specific to the harmonic potential or to one dimension. We now derive the conditions on the potential for it to occur for two overdamped particles in arbitrary spatial dimension $d$. Consider two particles at positions $\bm{x}_1,\bm{x}_2\in\mathbb{R}^d$ described by the Langevin equations 
\begin{subequations}
\label{eq:langevin_2pt}
    \begin{align}
    \dot{\bm{x}}_1 &= -\frac{1}{\gamma_1} \nabla_{1} V(\bm{x}_1, \bm{x}_2) + \sqrt{2D_1}\, \bm{\eta}_1,\\
    \dot{\bm{x}}_2 &= -\frac{1}{\gamma_2} \nabla_{2} V(\bm{x}_1, \bm{x}_2) + \sqrt{2D_2}\, \bm{\eta}_2,
    \end{align}
\end{subequations}
with independent white noises $\langle \bm{\eta}_i(t)\otimes\bm{\eta}_j(t')\rangle=\mathbb{I}\delta_{i,j}\delta(t-t')$ where $\mathbb{I}$ is the $d$-dimensional identity matrix. Here, $\nabla_i$ is the gradient with respect to coordinates of particle $i$. The system is out of equilibrium whenever the temperatures $T_i=D_i/k_B\gamma_i$ differ.

The time-reversed trajectories follow the dual Langevin equations, which for Eqs.~\eqref{eq:langevin_2pt} are
\begin{subequations}
    \begin{align}
    \Dot{\bm{x}}_1 = \frac{1}{\gamma_1}\nabla_1V(\bm{x}_1,\bm{x}_2)+2D_1\nabla_1\ln(P^s(\bm{x}_1,\bm{x}_2))+\sqrt{2D_1}\eta_1,\\
    \Dot{\bm{x}}_2 = \frac{1}{\gamma_2} \nabla_2V(\bm{x}_1,\bm{x}_2)+2D_2\nabla_2\ln(P^s(\bm{x}_1,\bm{x}_2))+\sqrt{2D_2}\eta_2.
\end{align}
\end{subequations}
We ask: under what conditions are the dual dynamics statistically identical to the forward dynamics but with particle labels swapped, i.e., with $\bm{x}_1$ and $\bm{x}_2$ exchanged? If this is the case, any observable $O(\bm{x}_1, \bm{x}_2) = O(\bm{x}_2, \bm{x}_1)$ symmetric under particle exchange can not distinguish forward from time-reversed trajectories, even if time-reversal symmetry may be broken.

Matching the dual noise term of particle $1$ to the regular noise term of particle $2$ and vice versa requires the noise amplitudes to be equal, $D_1 = D_2 = D$, while either $T_i$ or $\gamma_i$ remain free. 
  Matching the corresponding drift terms additionally constrains the potential: $V$ must decompose into an exchange-symmetric part and single-particle terms satisfying a compatibility condition derived in App.~\ref{ap:potential_2}. 
It is satisfied for several natural classes of potentials:
(i) Symmetric interaction potential $V(\bm{x}_1,\bm{x}_2)=U(\bm{x}_1-\bm{x}_2)$ with $U(-\bm{x})=U(\bm{x})$.
(ii) Center-of-mass potential $V(\bm{x}_1, \bm{x}_2) = W(\bm{x}_1 + \bm{x}_2)$, which acts only on the center of mass coordinate. 
(iii) Separable external potential $V(\bm{x}_1,\bm{x}_2) = f(\bm{x}_1) + \frac{\gamma_2}{\gamma_1}f(\bm{x}_2)$, chosen such that both particles experience the drift term $-\nabla_{i}V(\bm{x}_1,\bm{x}_2)/\gamma_i$ despite the different friction coefficients.
Eq.~\eqref{eq:potential_general_solution} also shows that a log-sum potential of the form $-c \ln(W(\bm{x}_1+\bm{x}_2) + U(\bm{x}_1-\bm{x}_2))$ satisfies the condition, though the prefactor $c = 2D(1/\gamma_1-1/\gamma_2)/(1/\gamma_1^2-1/\gamma_2^2)$ is fixed by the system parameters, making this a less flexible class.

For any system in the above class, time-reversal symmetry is broken whenever $T_1 \neq T_2$ but no exchange-symmetric observable can detect it, regardless of the detection method or trajectory length. This obstruction can be lifted by breaking the exchange symmetry, e.g., by observing one particle only intermittently, so that the two particles contribute to the observable with different frequency, as demonstrated for the density of two harmonically coupled particles in Sec.~\ref{sec:example}. Two other possibilities to break the exchange symmetry are discussed in Sec.~\ref{sec:other_ways}.

\section{Other ways of symmetry breaking}
\label{sec:other_ways}
\subsection{Asymmetric weighting}
\begin{figure}[ht]
    \centering
    \includegraphics[width=0.75\linewidth]{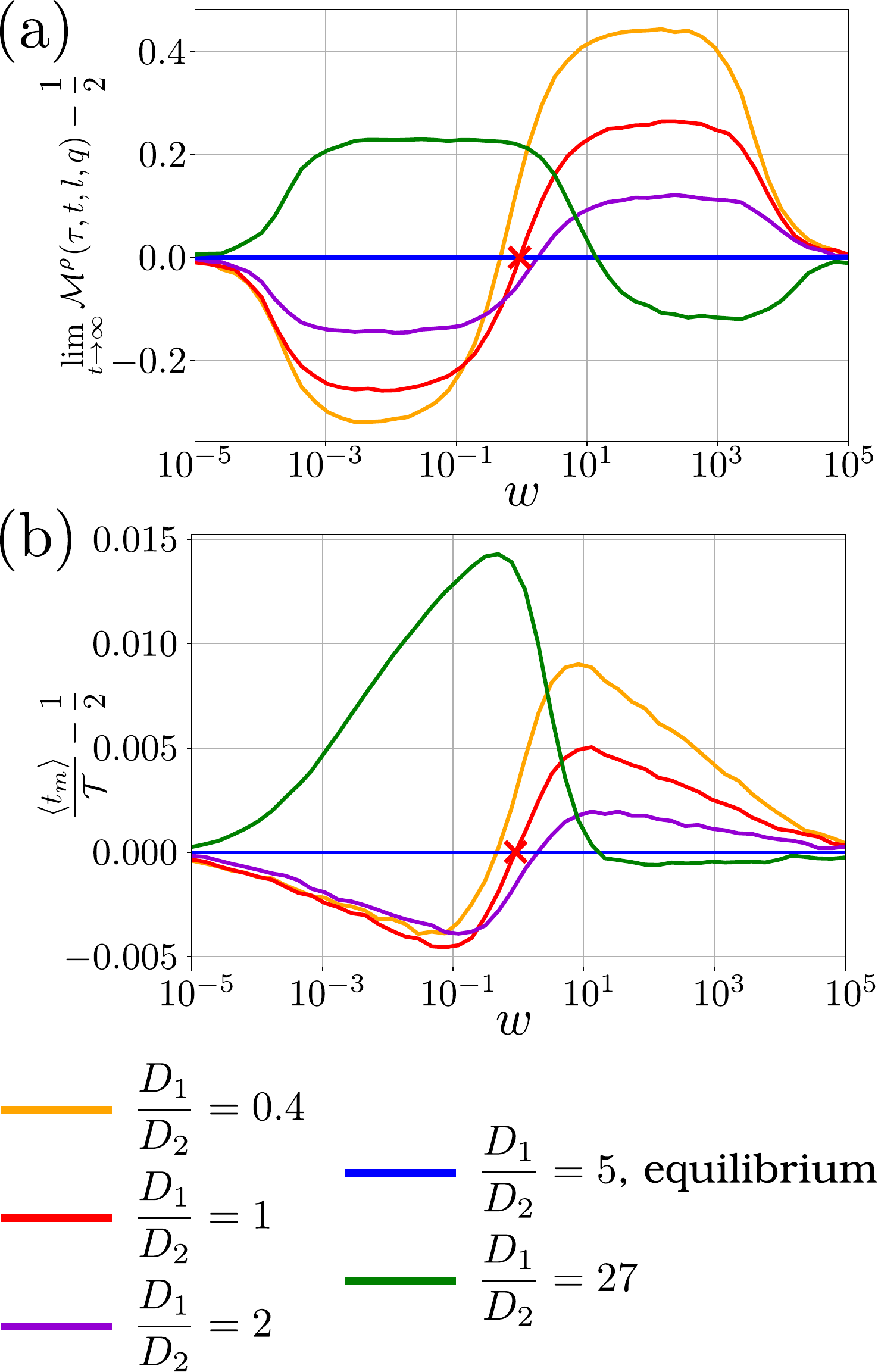}
    \caption{Deviation of (a) dMBR and (b) $\langle t_m\rangle/\mathcal{T}$ from $1/2$ as a function of weight $w$ for different $D_1/D_2$ indicated by the colors. We use the same parameters as in Figs.~\ref{fig:p_dMBR} and \ref{fig:p_tm}. The red cross marks the blind spot $D_1=D_2,w=1$. For the blue line, $T_1=T_2$ (equilibrium). Notably, the zero crossings of the curves for $D_1\not=D_2$ are at slightly different values of $w$ for a) compared to b).}
    \label{fig:w}
\end{figure}

We return to the one-dimensional harmonic example of Sec.~\ref{sec:example}. In that section, we demonstrated that using $p<1$ breaks the symmetry, and enables detection of time reversal symmetry via the density of Eq.~\eqref{eq:density_ft}. Here we consider an alternative way to break the exchange-symmetry blindness, namely by  asymmetrically weighting  the two particles, i.e., by writing
\begin{align}\rho_q^w =  (e^{iqx_1(t)}+we^{iqx_2(t)})/(1+|w|).\label{eq:rhow}
\end{align}
The two particles contribute unequally for $w \neq 1$, breaking the exchange symmetry. Also in this case, the long time dMBR can be found analytically in the limit $l\rightarrow 0$, see Eq.~\eqref{eq:dMBR_2hcpt_w_longtime}. This analytical expression  reveals that dMBR is purely real for any real $w$ and $q$, a property we prove in App.~\ref{ap:dMBR_w}.
The results for dMBR and $\langle t_m\rangle/\mathcal{T}$ for the model of Eqs.~\eqref{eqs:langevin_2harmpt}, using $\rho_q^w$, are shown in Fig.~\ref{fig:w}. The results are obtained from simulation because the numerical integration of Eq.~\eqref{eq:dMBR_2hcpt_w_longtime} tends to become unstable for large and small $w$. 

In the limits $w\rightarrow0$ and $w\rightarrow\infty$, only one of the particles contributes to the density of Eq.~\eqref{eq:rhow}. Since the system is Gaussian, the 1d trajectory of a single particle is time-reversal symmetric, as is its Fourier transform.  Therefore, no time-reversal symmetry breaking is detected for $w\rightarrow0$ and $w\rightarrow\infty$.
For $w = 1$ we recover the symmetric density and the blindness: consistent with Sec.~\ref{sec:symmetries}, dMBR and $\langle t_m\rangle/\mathcal{T}$ both converge to $1/2$ for $D_1=D_2$ at $w = 1$ (red cross in Fig.~\ref{fig:w}). Notably, $w = 1$ is never the optimal choice for detection - even for $D_1\neq D_2$ 
an asymmetric weight can increase the deviation from $1/2$. 

Comparing Figs.~\ref{fig:p_dMBR}, \ref{fig:p_tm}, and~\ref{fig:w}, the maximum achievable deviation from $1/2$ is of similar magnitude as for the intermitted observation.

\subsection{Different wavenumbers}
\begin{figure}[ht]
    \centering
    \includegraphics[width=0.75\linewidth]{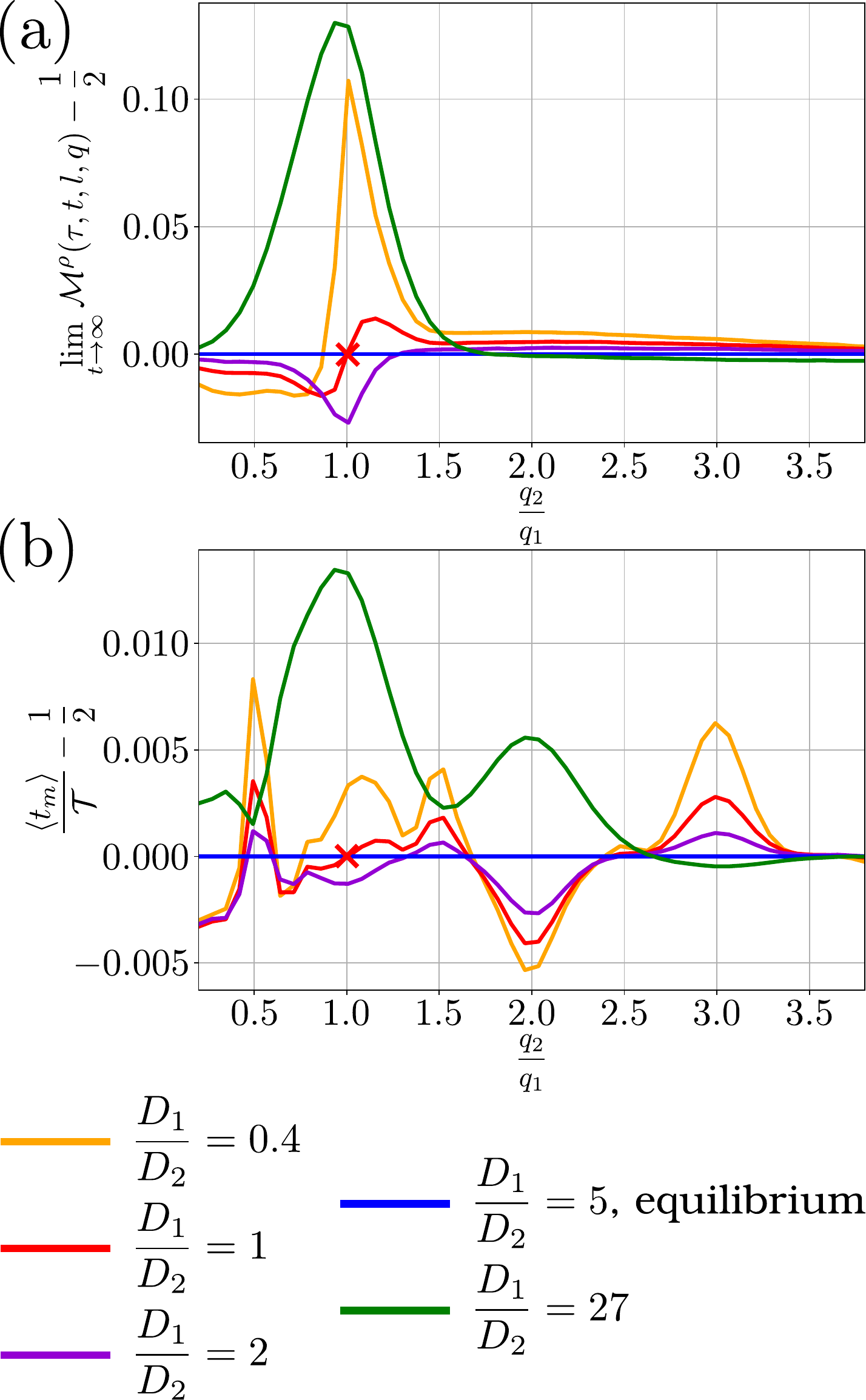}
    \caption{Deviation of (a) dMBR and (b) $\langle t_m\rangle/\mathcal{T}$ from $1/2$ as a function of the wavenumber ratio $q_1/q_2$ and for different $D_1/D_2$ indicated by the colors. We use the same parameters as in Figs.~\ref{fig:p_dMBR} and \ref{fig:p_tm} and keep $q_1=\sqrt{3k/(2k_\mathrm{B}(T_1+T_2))}$ fixed. The red cross marks the blind spot $D_1=D_2,q_1=q_2$. For the blue line, $T_1=T_2$ (equilibrium).}
    \label{fig:q}
\end{figure}

Using different wavenumbers in the density, i.e., 
\begin{align}
\rho_{q_1,q_2} = (e^{iq_1x_1} + e^{iq_2x_2})/2
\end{align}
also breaks the exchange symmetry for $q_1\neq q_2$. 
The results for dMBR and $\langle t_m\rangle/\mathcal{T}$ as a function of $q_1/q_2$ obtained from simulation are shown in Fig.~\ref{fig:q}. For $q_1=q_2$, the exchange symmetry is restored and both detection methods return to $1/2$ at $D_1=D_2$, consistent with the exchange-symmetry blindness (red cross in Fig.~\ref{fig:q}).

For $q_1\neq q_2$, exchange symmetry is broken and dMBR and $\langle t_m\rangle/\mathcal{T}$ deviate from $1/2$ also for $D_1=D_2$. 
For $D_1\not=D_2$, the deviation of dMBR from $1/2$ is strongly concentrated around $q_1=q_2$ and drops rapidly for different wavenumbers.

The mean time to reach a maximum shown in Fig.~\ref{fig:q}(b), on the other hand, behaves differently. Rather than decaying monotonically, the deviation from $1/2$ shows several local maxima of large amplitude at ratios $q_2/q_1 \approx 0.5,1.5 ,2, 3$, comparable in magnitude to the maximum near $q_2/q_1 = 1$. For this method, an appropriately chosen ratio $q_2/q_1 \neq 1$ can therefore be a competitive strategy for detection, and $q_1$ close to $q_2$ is not necessarily the optimal choice.

Compared to intermitted observation and weighted density, the non-equilibrium signal  of dMBR and $\langle t_m\rangle$ is however small. 

\section{Discussion}
\label{sec:discussion}
We have shown that for two harmonically coupled particles at different temperatures, observing one particle only intermittently can enhance rather than degrade the detection of broken time-reversal symmetry of the density. The underlying reason is an exchange-symmetry blindness: when the noise amplitudes are equal, time reversal is statistically equivalent to swapping particle labels, so any observable symmetric under particle exchange - including the standard density - cannot detect broken time-reversal symmetry, regardless of the detection method applied. This blindness is not a failure of statistical power but a structural property of the observable.

The blind spot can be lifted by breaking the exchange symmetry of the observable, e.g., by decreasing observation probability: observing one particle only intermittently causes the two particles to contribute with different frequencies, breaking the exchange symmetry and restoring detectability. The optimal observation probability  is below $1$ for a range of system parameters for both detection methods we used - observing less is strictly better than observing fully. Other ways to break the exchange symmetry is asymmetric weighting of the particles in the density or choosing different wavenumbers for the different particles. This is less surprising conceptually, but the optimal weight and wavenumber ratio are non-trivial and depend on both system parameters and the detection method used.

Our results have practical implications, e.g., for particle tracking experiments in living cells. Tracking algorithms operating on intracellular vesicles intermittently lose individual particles - due to differences in size, brightness, or position relative to the focal plane. This is typically treated as a source of error to be minimized. Our analysis suggests that such losses, when they affect one particle more than another consistently, can in fact enhance the detection of non-equilibrium activity. An open direction is the generalization to larger systems. 

\section*{Acknowledgements}
We thank Timo Betz, Sarah Louisa Lädke, Christian Jes\'{u}s Mu\~{n}oz Pel\'{a}ez, Jannis Fischer, Lukas Abegg, and Christian Maes for fruitful discussion.

\appendix

\section{Potential condition for two particles}
\label{ap:potential_2}
Consider a system of two overdamped particles described by Eq.~\eqref{eq:langevin_2pt}. Matching the noise terms of the dual dynamics to those of the forward dynamics after particle exchange requires equal noise amplitudes $D_1=D_2=D$. Additionally, we require the dual drift of particle $1$ to equal the drift of particle $2$ and vice versa. From this, it follows that
\begin{align}
\label{eq:forward_dual_matching}
    2D\nabla_{i}\ln(P^s(\bm{x}_1,\bm{x}_2)) = -\frac{1}{\gamma_{\Bar{i}}}\nabla_{i}V(\bm{x}_2,\bm{x}_1)-\frac{1}{\gamma_i}\nabla_{i}V(\bm{x}_1,\bm{x}_2),
\end{align}
where $\gamma_{\Bar{i}}=\gamma_2$ for $i=1$ and $\gamma_1$ for $i=2$. We then find for all pairs $i,j$ the necessary condition \footnote{We assume that the potential is smooth enough for the partial derivatives to commute.}
\begin{equation}
    \left(\frac{1}{\gamma_1}-\frac{1}{\gamma_2}\right)\left(\partial_{x_{i,1}}\partial_{x_{j,2}}V(\bm{x}_1,\bm{x}_2)-\partial_{x_{i,1}}\partial_{x_{j,2}}V(\bm{x}_2,\bm{x}_1)\right)=0.
\end{equation}
Since we seek non-equilibrium solutions with  $\gamma_1\neq\gamma_2$ (noting that $D_1=D_2$ and $\gamma_1=\gamma_2$ would imply $T_1=T_2$), we need the term in the second bracket to vanish. Therefore, the potential is a sum of a symmetric part $V_\mathrm{sym}(\bm{x}_1,\bm{x}_2)=V_\mathrm{sym}(\bm{x}_2,\bm{x}_1)$ and terms $f(\bm{x}_1),g(\bm{x}_2)$ depending only on one of the particles. From Eq.~\eqref{eq:forward_dual_matching}, we find
\begin{equation}
\label{eq:P^s_2pt}
\begin{split}
      \ln P^s(\bm{x}_1, \bm{x}_2) = -\frac{1}{2D}\left(\frac{1}{\gamma_1} + \frac{1}{\gamma_2}\right) V_{\rm sym}(\bm{x}_1, \bm{x}_2)\\
      + \frac{f(\bm{x}_1) + f(\bm{x}_2)}{\gamma_1} + \frac{g(\bm{x}_1) + g(\bm{x}_2)}{\gamma_2}.
\end{split}
\end{equation}
Inserting Eq.~\eqref{eq:P^s_2pt} into the Fokker-Planck equation $\partial_tP^s=0$ and requiring the result to vanish for all $\bm{x}_1,\bm{x}_2$ yields the compatibility condition
\begin{widetext}
    \begin{equation}
    \label{eq:potential_2}
    \begin{split}
        \biggl(\frac{1}{\gamma_1}-\frac{1}{\gamma_2}\biggr)(\Delta_1V_\mathrm{sym}-\Delta_2V_\mathrm{sym})+\frac{\Delta_1 f(\bm{x}_1)-\Delta_2 f(\bm{x}_2)}{\gamma_1}-\frac{\Delta_1 g(\bm{x}_1)-\Delta_2g(\bm{x}_2)}{\gamma_2}\\
    -\frac{1}{2D}\biggr[\biggl(\frac{1}{\gamma_1^2}-\frac{1}{\gamma_2^2}\biggl)\left(\left|\nabla_1V_\mathrm{sym}\right|^2-\left|\nabla_2V_\mathrm{sym}\right|^2\right)+\frac{\left|\nabla_1 f(\bm{x}_1)\right|^2-\left|\nabla_2 f(\bm{x}_2)\right|^2}{\gamma_1^2}-\frac{\left|\nabla_1 g(\bm{x}_1)\right|^2-\left|\nabla_2 g(\bm{x}_2)\right|^2}{\gamma_2^2}\\
     +\frac{2}{\gamma_1^2}\left(\nabla_1 f(\bm{x}_1)\cdot\nabla_1V_\mathrm{sym}-\nabla_2 f(\bm{x}_2)\cdot\nabla_2V_\mathrm{sym}\right)-\frac{2}{\gamma_2^2}\left(\nabla_1 g(\bm{x}_1)\cdot\nabla_1V_\mathrm{sym}-\nabla_2 g(\bm{x}_2)\cdot\nabla_2V_\mathrm{sym}\right)\biggl]=0.
    \end{split}
\end{equation}
\end{widetext}
Here, $\Delta_i$ is the Laplace operator with respect to the coordinates of particle $i$, and $V_{\rm sym}=V_{\rm sym}(\bm{x}_1,\bm{x}_2)$.

This condition can be satisfied by a broad class of potentials. Note that adding any function $u(x_1)+u(x_2)$ to $V_{\rm sym}$ and subtracting it from $f$ and $g$ leaves $V$ unchanged. This gauge freedom can be used to eliminate the cross-terms between $V_{\rm sym}$ and $f, g$ in Eq.~\eqref{eq:potential_2}. Choosing $u$ that way, we find a general class of solutions
\begin{equation}
\begin{split}
    V(\bm{x}_1,\bm{x}_2)=-\frac{1}{2D}\left(\frac{1}{\gamma_1}+\frac{1}{\gamma_2}\right)\ln\left(h(\bm{x}_1,\bm{x}_2)\right)\\
    +\left(1+\frac{\gamma_2}{\gamma_1}\right)\left(f(\bm{x}_1)+\frac{\gamma_2}{\gamma_1}f(\bm{x}_2)\right),
\end{split}
\end{equation}
where $h$ is symmetric under exchange of $\bm{x}_1,\bm{x}_2$ and solves the partial differential equation
\begin{align}
    \notag\left(\Delta_{1}+\frac{\gamma_1+\gamma_2}{D\gamma_1^2}\nabla_1f(\bm{x}_1)\cdot\nabla_{1}\right)h(\bm{x}_1,\bm{x}_2)=\\
    \left(\Delta_{2}+\frac{\gamma_1+\gamma_2}{D\gamma_1^2}\nabla_2f(\bm{x}_2)\cdot\nabla_{2}\right)h(\bm{x}_1,\bm{x}_2).
\end{align}
The condition simplifies considerably when no single-particle terms are present ($f = g = 0$). In this special case, $h$ has to solve the ultrahyperbolic equation
\begin{equation}
\label{eq:ultrahyperbolic}
\begin{split}
    \Delta_{1}h(\bm{x}_1,\bm{x_2})-\Delta_{2}h(\bm{x}_1,\bm{x}_2)=0.
\end{split}
\end{equation}
Therefore, $V(\bm{x}_1,\bm{x}_2)=W(\bm{x}_1+\bm{x}_2)$ (potential only acting on center of mass), or $V(\bm{x}_1,\bm{x}_2)= U(\bm{x}_1-\bm{x}_2)$ (interaction potential), are possible solutions. In the latter case, we additionally require $U(\bm{x}) = U(-\bm{x})$ because $V=V_{\rm sym}$ must be symmetric under exchange of $\bm{x}_1,\bm{x}_2$. More generally,
\begin{equation}
\label{eq:potential_general_solution}
    V(\bm{x}_1,\bm{x}_2)=-2D\frac{\frac{1}{\gamma_1}-\frac{1}{\gamma_2}}{\frac{1}{\gamma_1^2}-\frac{1}{\gamma_2^2}}\ln(W(\bm{x}_1+\bm{x}_2)+U(\bm{x}_1-\bm{x}_2)),
\end{equation}
with arbitrary function $W$ an arbitrary $U$ satisfying $U(\bm{x})=U(-\bm{x})$. These are the cases discussed in Sec.~\ref{sec:general_2pt}. In $1d$, this is the full solution. In higher dimension, there are more solutions \cite{courant_methods}. Any linear combination of solutions is again a solution of Eq.~\eqref{eq:ultrahyperbolic}, and the logarithm of this linear combination is a potential satisfying Eq.~\eqref{eq:potential_2}.

\section{Analytical solution dMBR}
\subsection{Weighted density}
\label{ap:dMBR_w}
For the model system described by Eqs.~\eqref{eqs:langevin_2harmpt} with weighted density $\rho_q(t)=(e^{iqx_1(t)}+we^{iqx_2(t)}/(1+w)$, we can calculate dMBR in the limit of small $l$ and find
\begin{widetext}
\begin{align}
\label{eq:dMBR_2hcpt_w}
    \mathcal{M}&_w^\rho(\tau,t,l,q)=\frac{\sqrt{c(4a_\tau b_\tau-d_\tau^2)}}{2\pi^{3/2}}\int\mathrm{d}x\mathrm{d}y\mathrm{d}ze^{-b_\tau x^2}e^{-\frac{(4a_\tau b_\tau-d_\tau^2)}{4b_\tau}y^2}e^{-cz^2}\\
    \notag\times& \frac{e^{iq\frac{\gamma_2}{\gamma_1+\gamma_2}z}+we^{-iq\frac{\gamma_1}{\gamma_1+\gamma_2}z}-e^{-\frac{q^2}{4b_t}}(e^{-q^2\frac{(\frac{\gamma_2}{\gamma_1+\gamma_2}-\frac{d_t}{2b_t})^2b_t}{4a_tb_t-d_t^2}}e^{iqe^{-\frac{k}{\gamma_\mu}t}\frac{\gamma_2}{\gamma_1+\gamma_2}z}+we^{-q^2\frac{(-\frac{\gamma_1}{\gamma_1+\gamma_2}-\frac{d_t}{2b_t})^2b_t}{4a_tb_t-d_t^2}}e^{-iqe^{-\frac{k}{\gamma_\mu}t}\frac{\gamma_1}{\gamma_1+\gamma_2}z})}{e^{iq\frac{\gamma_2}{\gamma_1+\gamma_2}z}+we^{-iq\frac{\gamma_1}{\gamma_1+\gamma_2}z}-e^{iq(x-\frac{d_\tau}{2b_\tau}e^{-\frac{k}{\gamma_\mu}\tau}y+\frac{d_\tau(1-e^{-\frac{2k}{\gamma_\mu}\tau})}{2b_\tau}z)}(e^{iq\frac{\gamma_2}{\gamma_1+\gamma_2}(y+e^{-\frac{k}{\gamma_\mu}\tau}z)}+we^{-iq\frac{\gamma_1}{\gamma_1+\gamma_2}(y+e^{-\frac{k}{\gamma_\mu}\tau}z)})}.
\end{align}
\end{widetext}
To obtain the result for the symmetric density, set $w=1$. The coefficients $a,b,c$, and $d$ are given by
\begin{widetext}
\begin{subequations}
 \label{eq:coefficients}
 \begin{align}
    a_t=&\frac{k^2 t\left(1-e^{-\frac{k  }{\gamma_\mu}t}\right)^{-1} (\gamma_1+\gamma_2) (\gamma_1 T_1+\gamma_2 T_2) }{2 k_{\mathrm{B}}  \left(k t \left(1+e^{-\frac{k  }{\gamma_\mu}t}\right)(\gamma_1 T_1+\gamma_2 T_2)(\gamma_2 T_1+\gamma_1 T_2)-2 \gamma_1 \gamma_2\gamma_\mu (T_1-T_2)^2 \left(1-e^{-\frac{k  }{\gamma_\mu}t}\right)\right)},\\
    b_t=&\frac{ k(\gamma_1+\gamma_2)^2 (1+e^{-\frac{k}{\gamma_\mu}t})(\gamma_2T_1+\gamma_1T_2)}{4 k_{\mathrm{B}} \left(k t  \left(1+e^{-\frac{k  }{\gamma_\mu}t}\right)(\gamma_1 T_1+\gamma_2 T_2)(\gamma_2 T_1+\gamma_1 T_2)-2 \gamma_1 \gamma_2\gamma_\mu (T_1-T_2)^2 \left(1-e^{-\frac{k  }{\gamma_\mu}t}\right)\right)},\\
    c =&\frac{k(\gamma_1+\gamma_2)}{2k_{\mathrm{B}}(\gamma_2T_1+\gamma_1T_2)},\\
    d_t=&\frac{ \gamma_\mu k(\gamma_1+\gamma_2)^2(T_2-T_1) }{ k_{\mathrm{B}} \left(k t  \left(1+e^{-\frac{k  }{\gamma_\mu}t}\right)(\gamma_1 T_1+\gamma_2 T_2)(\gamma_2 T_1+\gamma_1 T_2)-2 \gamma_1 \gamma_2 \gamma_\mu (T_1-T_2)^2 \left(1-e^{-\frac{k  }{\gamma_\mu}t}\right)\right)}.
\end{align}   
\end{subequations}
\end{widetext}
Here, $1/\gamma_\mu=1/\gamma_1+1/\gamma_2$. Note that, although generally complex, dMBR is a purely real quantity in this system, if $w$ and $q$ are real. The imaginary part of the integral is asymmetric under changing the sign of $x,y$, and $z$ simultaneously while the real part is symmetric. The integral can not be solved analytically, but numerically.
Since $b_t\rightarrow 0$ for $t\rightarrow\infty$, 
\begin{widetext}
\begin{align}
\label{eq:dMBR_2hcpt_w_longtime}
    \lim_{t\rightarrow\infty}\mathcal{M}&_w^\rho(\tau,t,l,q)=\frac{\sqrt{c(4a_\tau b_\tau-d_\tau^2)}}{2\pi^{3/2}}\int\mathrm{d}x\mathrm{d}y\mathrm{d}ze^{-b_\tau x^2}e^{-\frac{(4a_\tau b_\tau-d_\tau^2)}{4b_\tau}y^2}e^{-cz^2}\\
    \notag\times& \frac{e^{iq\frac{\gamma_2}{\gamma_1+\gamma_2}z}+we^{-iq\frac{\gamma_1}{\gamma_1+\gamma_2}z}}{e^{iq\frac{\gamma_2}{\gamma_1+\gamma_2}z}+we^{-iq\frac{\gamma_1}{\gamma_1+\gamma_2}z}-e^{iq(x-\frac{d_\tau}{2b_\tau}e^{-\frac{k}{\gamma_\mu}\tau}y+\frac{d_\tau(1-e^{-\frac{2k}{\gamma_\mu}\tau})}{2b_\tau}z)}(e^{iq\frac{\gamma_2}{\gamma_1+\gamma_2}(y+e^{-\frac{k}{\gamma_\mu}\tau}z)}+we^{-iq\frac{\gamma_1}{\gamma_1+\gamma_2}(y+e^{-\frac{k}{\gamma_\mu}\tau}z)})}.
\end{align}
\end{widetext}

\subsection{Reduced detection probability}
\label{ap:dMBR_p}
Seeing particle $2$ with probability $p$, we obtain for $l\rightarrow 0$
\begin{widetext}
\begin{align}
\label{eq:dMBR_2hcpt_p}
    \notag\mathcal{M}&_p^\rho(\tau,t,l,q)=\frac{\sqrt{c(4a_\tau b_\tau-d_\tau^2)}}{2\pi^{3/2}}\int\mathrm{d}x\mathrm{d}y\mathrm{d}ze^{-b_\tau x^2}e^{-\frac{(4a_\tau b_\tau-d_\tau^2)}{4b_\tau}y^2}e^{-cz^2}\\
    \notag\times&p^2 \frac{e^{iq\frac{\gamma_2}{\gamma_1+\gamma_2}z}+e^{-iq\frac{\gamma_1}{\gamma_1+\gamma_2}z}-e^{-\frac{q^2}{4b_t}}((2-p)e^{-q^2\frac{(\frac{\gamma_2}{\gamma_1+\gamma_2}-\frac{d_t}{2b_t})^2b_t}{4a_tb_t-d_t^2}}e^{iqe^{-\frac{k}{\gamma_\mu}t}\frac{\gamma_2}{\gamma_1+\gamma_2}z}+pe^{-q^2\frac{(-\frac{\gamma_1}{\gamma_1+\gamma_2}-\frac{d_t}{2b_t})^2b_t}{4a_tb_t-d_t^2}}e^{-iqe^{-\frac{k}{\gamma_\mu}t}\frac{\gamma_1}{\gamma_1+\gamma_2}z})}{e^{iq\frac{\gamma_2}{\gamma_1+\gamma_2}z}+e^{-iq\frac{\gamma_1}{\gamma_1+\gamma_2}z}-e^{iq(x-\frac{d_\tau}{2b_\tau}e^{-\frac{k}{\gamma_\mu}\tau}y+\frac{d_\tau(1-e^{-\frac{2k}{\gamma_\mu}\tau})}{2b_\tau}z)}(e^{iq\frac{\gamma_2}{\gamma_1+\gamma_2}(y+e^{-\frac{k}{\gamma_\mu}\tau}z)}+e^{-iq\frac{\gamma_1}{\gamma_1+\gamma_2}(y+e^{-\frac{k}{\gamma_\mu}\tau}z)})}\\
    \notag\times&p(1-p) \frac{e^{iq\frac{\gamma_2}{\gamma_1+\gamma_2}z}+e^{-iq\frac{\gamma_1}{\gamma_1+\gamma_2}z}-e^{-\frac{q^2}{4b_t}}((2-p)e^{-q^2\frac{(\frac{\gamma_2}{\gamma_1+\gamma_2}-\frac{d_t}{2b_t})^2b_t}{4a_tb_t-d_t^2}}e^{iqe^{-\frac{k}{\gamma_\mu}t}\frac{\gamma_2}{\gamma_1+\gamma_2}z}+pe^{-q^2\frac{(-\frac{\gamma_1}{\gamma_1+\gamma_2}-\frac{d_t}{2b_t})^2b_t}{4a_tb_t-d_t^2}}e^{-iqe^{-\frac{k}{\gamma_\mu}t}\frac{\gamma_1}{\gamma_1+\gamma_2}z})}{e^{iq\frac{\gamma_2}{\gamma_1+\gamma_2}z}+e^{-iq\frac{\gamma_1}{\gamma_1+\gamma_2}z}-2e^{iq(x-\frac{d_\tau}{2b_\tau}e^{-\frac{k}{\gamma_\mu}\tau}y+\frac{d_\tau(1-e^{-\frac{2k}{\gamma_\mu}\tau})}{2b_\tau}z)}e^{iq\frac{\gamma_2}{\gamma_1+\gamma_2}(y+e^{-\frac{k}{\gamma_\mu}\tau}z)}}\\
    \notag\times&(1-p)p \frac{2e^{iq\frac{\gamma_2}{\gamma_1+\gamma_2}z}-e^{-\frac{q^2}{4b_t}}((2-p)e^{-q^2\frac{(\frac{\gamma_2}{\gamma_1+\gamma_2}-\frac{d_t}{2b_t})^2b_t}{4a_tb_t-d_t^2}}e^{iqe^{-\frac{k}{\gamma_\mu}t}\frac{\gamma_2}{\gamma_1+\gamma_2}z}+pe^{-q^2\frac{(-\frac{\gamma_1}{\gamma_1+\gamma_2}-\frac{d_t}{2b_t})^2b_t}{4a_tb_t-d_t^2}}e^{-iqe^{-\frac{k}{\gamma_\mu}t}\frac{\gamma_1}{\gamma_1+\gamma_2}z})}{2e^{iq\frac{\gamma_2}{\gamma_1+\gamma_2}z}-e^{iq(x-\frac{d_\tau}{2b_\tau}e^{-\frac{k}{\gamma_\mu}\tau}y+\frac{d_\tau(1-e^{-\frac{2k}{\gamma_\mu}\tau})}{2b_\tau}z)}(e^{iq\frac{\gamma_2}{\gamma_1+\gamma_2}(y+e^{-\frac{k}{\gamma_\mu}\tau}z)}+e^{-iq\frac{\gamma_1}{\gamma_1+\gamma_2}(y+e^{-\frac{k}{\gamma_\mu}\tau}z)})}\\
    \times&(1-p)^2 \frac{2e^{iq\frac{\gamma_2}{\gamma_1+\gamma_2}z}-e^{-\frac{q^2}{4b_t}}((2-p)e^{-q^2\frac{(\frac{\gamma_2}{\gamma_1+\gamma_2}-\frac{d_t}{2b_t})^2b_t}{4a_tb_t-d_t^2}}e^{iqe^{-\frac{k}{\gamma_\mu}t}\frac{\gamma_2}{\gamma_1+\gamma_2}z}+pe^{-q^2\frac{(-\frac{\gamma_1}{\gamma_1+\gamma_2}-\frac{d_t}{2b_t})^2b_t}{4a_tb_t-d_t^2}}e^{-iqe^{-\frac{k}{\gamma_\mu}t}\frac{\gamma_1}{\gamma_1+\gamma_2}z})}{2e^{iq\frac{\gamma_2}{\gamma_1+\gamma_2}z}-2e^{iq(x-\frac{d_\tau}{2b_\tau}e^{-\frac{k}{\gamma_\mu}\tau}y+\frac{d_\tau(1-e^{-\frac{2k}{\gamma_\mu}\tau})}{2b_\tau}z)}e^{iq\frac{\gamma_2}{\gamma_1+\gamma_2}(y+e^{-\frac{k}{\gamma_\mu}\tau}z)}}.
\end{align}
\end{widetext}
The long-time limit of this is
\begin{widetext}
\begin{align}
\label{eq:dMBR_2hcpt_p_longtime}
    \notag\lim_{t\rightarrow\infty}\mathcal{M}&_p^\rho(\tau,t,l,q)=\frac{(1-p)^2}{2}+\frac{\sqrt{c(4a_\tau b_\tau-d_\tau^2)}}{2\pi^{3/2}}\int\mathrm{d}x\mathrm{d}y\mathrm{d}ze^{-b_\tau x^2}e^{-\frac{(4a_\tau b_\tau-d_\tau^2)}{4b_\tau}y^2}e^{-cz^2}\\
    \notag\times&p^2 \frac{e^{iq\frac{\gamma_2}{\gamma_1+\gamma_2}z}+e^{-iq\frac{\gamma_1}{\gamma_1+\gamma_2}z}}{e^{iq\frac{\gamma_2}{\gamma_1+\gamma_2}z}+e^{-iq\frac{\gamma_1}{\gamma_1+\gamma_2}z}-e^{iq(x-\frac{d_\tau}{2b_\tau}e^{-\frac{k}{\gamma_\mu}\tau}y+\frac{d_\tau(1-e^{-\frac{2k}{\gamma_\mu}\tau})}{2b_\tau}z)}(e^{iq\frac{\gamma_2}{\gamma_1+\gamma_2}(y+e^{-\frac{k}{\gamma_\mu}\tau}z)}+e^{-iq\frac{\gamma_1}{\gamma_1+\gamma_2}(y+e^{-\frac{k}{\gamma_\mu}\tau}z)})}\\
    \notag\times&p(1-p) \frac{e^{iq\frac{\gamma_2}{\gamma_1+\gamma_2}z}+e^{-iq\frac{\gamma_1}{\gamma_1+\gamma_2}z}}{e^{iq\frac{\gamma_2}{\gamma_1+\gamma_2}z}+e^{-iq\frac{\gamma_1}{\gamma_1+\gamma_2}z}-2e^{iq(x-\frac{d_\tau}{2b_\tau}e^{-\frac{k}{\gamma_\mu}\tau}y+\frac{d_\tau(1-e^{-\frac{2k}{\gamma_\mu}\tau})}{2b_\tau}z)}e^{iq\frac{\gamma_2}{\gamma_1+\gamma_2}(y+e^{-\frac{k}{\gamma_\mu}\tau}z)}}\\
    \times&(1-p)p \frac{2e^{iq\frac{\gamma_2}{\gamma_1+\gamma_2}z}}{2e^{iq\frac{\gamma_2}{\gamma_1+\gamma_2}z}-e^{iq(x-\frac{d_\tau}{2b_\tau}e^{-\frac{k}{\gamma_\mu}\tau}y+\frac{d_\tau(1-e^{-\frac{2k}{\gamma_\mu}\tau})}{2b_\tau}z)}(e^{iq\frac{\gamma_2}{\gamma_1+\gamma_2}(y+e^{-\frac{k}{\gamma_\mu}\tau}z)}+e^{-iq\frac{\gamma_1}{\gamma_1+\gamma_2}(y+e^{-\frac{k}{\gamma_\mu}\tau}z)})}.
\end{align}
\end{widetext}
We used that in the case of only observing particle $1$, dMBR converges to $1/2$.
Long-time dMBR is a second-order polynomial in $p$ and thus has exactly one extremum. The integrals over $x,y,z$ can not be solved analytically, but they are independent of $p$. We can therefore write
\begin{equation}
    \lim_{t\rightarrow\infty}\mathcal{M}_p^\rho(\tau,t,l,q) = \frac{(1-p)^2}{2}+\alpha p^2+\beta p(1-p),
\end{equation}
where $\alpha,\beta$ are the integrals in the second and the last two lines of Eq.~\eqref{eq:dMBR_2hcpt_p_longtime}, respectively.
The extremum of this function is at $p^\ast=\frac{1}{2}\frac{1-\beta}{\frac{1}{2}+\alpha-\beta}$. For this value,
\begin{equation}
    \lim_{t\rightarrow\infty}\mathcal{M}_{p^\ast}^\rho(\tau,t,l,q)=\frac{1}{2}-\frac{1}{4}\frac{(1-\beta)^2}{\frac{1}{2}+\alpha-\beta}.
\end{equation}
Since $p$ is a probability, $p^* \in (0,1)$ is required for the extremum to be physically meaningful. When this is the case and $|\frac{1}{4}\frac{(1-\beta-\delta)^2}{\frac{1}{2}+\alpha-\beta-\delta}| > |\alpha|$, the deviation from $1/2$ at $p^*$ exceeds that at $p = 1$. Reducing the observation probability of particle 2 then enhances detection of broken time-reversal symmetry.

\bibliography{Bib} 
\end{document}